%% file: dust.tex
\documentclass{article}

\usepackage{microtype}
\usepackage{graphicx}
\usepackage{subcaption}
\usepackage{booktabs}

\usepackage{hyperref}

\usepackage[preprint]{icml2027}

\usepackage{orcidlink}
\usepackage{amsmath}
\usepackage{amssymb}
\usepackage{mathtools}
\usepackage{amsthm}

\usepackage[capitalize,noabbrev]{cleveref}
\usepackage{multirow}
\usepackage{float}
\usepackage{stfloats}

\theoremstyle{plain}

\theoremstyle{definition}

\theoremstyle{remark}

\icmltitlerunning{DUST: A Discrete Ultrasound Tokenizer Inspired by Speckle Physics}

\makeatletter\newcommand{\settabletype}{\def\@captype{table}}\makeatother
\begin{document}

\twocolumn[
  \icmltitle{DUST: A Discrete Ultrasound Tokenizer Inspired by Speckle Physics}

  \icmlsetsymbol{equal}{*}

  \begin{icmlauthorlist}
    \icmlauthor{Tal Grutman\texorpdfstring{\,\orcidlink{0009-0000-8192-4958}}{}}{sbme}
    \icmlauthor{Tali Ilovitsh\texorpdfstring{\,\orcidlink{0000-0001-6215-0299}}{}}{sbme}
  \end{icmlauthorlist}

  \icmlaffiliation{sbme}{School of Biomedical Engineering, Tel-Aviv University, Tel-Aviv, Israel}
  \icmlcorrespondingauthor{Tali Ilovitsh}{ilovitsh@tauex.tau.ac.il}

  \icmlkeywords{Ultrasound, Medical Imaging, Tokenizer, Discrete Diffusion, Generative Models}

  \vskip 0.3in
]

\printAffiliationsAndNotice{}
        
\begin{abstract}
Generative models exhibit limited performance in ultrasound imaging, with many relying on discrete tokens to represent image patches.
We hypothesize that conventional image tokenizers inefficiently allocate codebook capacity to individual speckle realizations rather than their underlying acoustic statistics.
We formulate a speckle model that embeds speckle physics into the tokenizer's codebook to train a discrete ultrasound tokenizer (DUST) drawing random speckle from predicted local statistics.
Through numerical simulations and downstream experiments with generative models trained on tokenizers in controlled conditions, we show that DUST's tokens are highly correlated with basic acoustic physics (r=0.82--0.91 speckle variability, r=0.61--0.96 grain size at codebooks of 10 bits or above), and that generative models based on it create equally or more realistic images and videos compared to standard tokenizers at matched codebook size and training recipes.
Code and model weights will be available at \url{https://github.com/talg2324/dust}.
\end{abstract}

\section{Introduction}

Ultrasound is one of the most widely used modalities in medical imaging.
It is inexpensive, portable, real-time and free of ionizing radiation, but ultrasound images are hard to acquire and interpret.
This combination makes it a strong candidate for deep learning as models that can guide acquisition, read images, or generate realistic training data could carry expert-level ultrasound to more operators and more patients.
Nonetheless, ultrasound is widely excluded from popular medical imaging projects: \citet{ultrasound-clip} found that large medical imaging datasets had less than 5\% of ultrasound images,
the original MedGemma releases \citep{medgemma} did not support ultrasound at all, while MedGemma v2.0\footnote{\url{https://huggingface.co/collections/google/medgemma-2}} claims to support it without producing a single ultrasound benchmark result,
and \citet{u2-bench} found that frontier large vision-language models (LVLMs) could reliably identify ultrasound images but frequently performed worse than random guessing at actual clinical tasks.

There are several reasons why ultrasound has eluded the frontier of deep learning in medical imaging.
B-mode ultrasound images have much lower signal-to-noise ratio and contrast than other modalities, suffer from multiplicative speckle noise, and are presented in logarithmic scale at a user-specified dynamic range \citep{tusa}.
Images are typically acquired freehand leading to significant operator dependence at acquisition time.
There is a wide variety of clinical workflows in a particular ultrasound domain tied to sub-modalities within ultrasound (M-mode, color Doppler, power Doppler, etc.),
probe and acquisition type, and image post-processing that are ultimately decided by user preference.
For these reasons, it requires unique expertise to analyze ultrasound images, leading to a general shortage of high quality annotated data \citep{openh-rf}, especially in cases of pathology.

Discrete generative models and many VLMs interact with ultrasound images as tokens.
The tokenizer's role in generative modeling bottlenecks downstream applications, as image features ignored by the tokenizer cannot be detected by the downstream model.
Since tokenizers can be trained on unlabeled data that is much more available, they present an opportunity to overcome many of the challenges common to B-mode images, such as speckle noise.
Ideally, a trained tokenizer learns to adapt its latent representations to speckled B-mode textures, but typical reconstruction and perceptual losses treat speckle as image content.
Thus, standard tokenizers waste bits trying to adapt to random speckle, or just blur it out when constrained to lower bit rates.
Downstream models inherit these effects either as noisy or uninformative tokens.
Speckle, however, is a random texture characterized by the underlying physical properties of the tissue.
Rather than spending bits to encode each random speckle pattern, tokens could instead carry only the speckle \textit{statistics}, leaving the pattern itself to be rendered separately.

In this work, we aim to ease the burden of models operating on ultrasound images by integrating the speckle statistics into the tokenizer.
To isolate the effects of this approach, we compare tokenizers in a controlled setting with matched training recipe, codebook size, and model size.
Our contributions are as follows:
\begin{itemize}
    \item We propose and open-source DUST, a tokenizer inspired by ultrasound speckle physics.
    Through controlled numerical simulation we show that DUST creates tokens with interpretable meaning.
    \item We analyze the tradeoff of reconstruction and realism across various tokenizers, bit rates, and test data, finding that our tokenizer achieves superior realism at matched codebook size.
    \item We train image and video generation models at low and high bit rates to investigate the downstream implication of tokenizer choice, finding that models trained with our tokenizer show similar or improved realism with lower FID at conditional generation and better match the quality of original clips when generating long video rollouts.
\end{itemize}

\section{Related Work}
\subsection{Image Tokenizers}
Vector quantized variational autoencoders (VQ-VAE) \citep{vqvae} have dominated discrete image generation models by enabling them to operate in the compressed latent space \citep{vqgan}.
VQ-VAE is essentially a dictionary embedding model, encoding an image patch to a latent vector that is then matched to the nearest learned discrete code in its codebook.
VQ-VAE models are frequently used as tokenizers for image and video generation, either by training a discrete generative model to predict a codebook index \citep{gpt, discrete-diffusion} or by training the model to denoise continuous latent vectors directly \citep{ldm, vqvae-diffusion}.
Alternative quantizers such as finite scalar quantization (FSQ) \citep{fsq} and lookup-free quantization (LFQ) \citep{lfq} replace the learned codebook with a fixed grid of codes, removing learned code embeddings while largely maintaining generative results.

\subsection{Discrete Generative Modeling}
Both autoregressive \citep{ar} and diffusion \citep{discrete-diffusion, mdlm} based approaches can be applied to a trained tokenizer to sample new images from a training distribution.
Autoregressive models predict tokens in raster scan order while diffusion models can evaluate multiple tokens in parallel or even re-evaluate tokens \citep{remdm}.
Autoregressive models like VideoGPT \citep{videogpt} and LlamaGen \citep{llamagen} have continued to compete with diffusion models in realism.
Masked diffusion models are a special case of discrete diffusion models introduced in D3PM \citep{d3pm} where the forward diffusion step is constrained to masking a given token with some probability $p$.
Diffusion models excel at rapid generation because they unmask tokens in parallel, introducing hyperparameters at inference time that dictate the number of tokens to unmask per step (the schedule) as well as which tokens to decode.
Several masked diffusion recipes such as MaskGIT \citep{maskgit} and MUSE \citep{muse} have achieved competitive results in conditional image generation and editing.

\subsection{Medical Image Tokenizers}
To the best of our knowledge, there is no existing general-purpose ultrasound tokenizer, although specific sub-domain tokenizers do exist \citep{echopulse, ultravar}.
However, many general purpose tokenizers exist in medical imaging.
To achieve state-of-the-art cross-modality reconstruction and fidelity, discrete tokenizers like MedITok \citep{meditok} quantize each token with 8 codebooks of 4,096 codes (96 bits per token), while others like MedVTok \citep{medvtok} keep a continuous 48-channel latent per token, outside of the discrete autoencoder framework.
Although these papers report strong performance on benchmarks, their rates are far above the 10--14 bits per token used in standard image generation recipes like MaskGIT, MUSE and LlamaGen \citep{maskgit, muse, llamagen}.

\subsection{Modeling Ultrasound Speckle}
Several prior works have modeled ultrasound speckle and investigated its impact on image realism.
\citet{speckle-histology} used segmented histology images to extract collagen and cellular microstructure into numerical acoustic phantoms.
\citet{speckle-sos} used a Gaussian random field to model heterogeneous tissue and assigned random acoustic scatterers to produce realistic speckle in the k-Wave acoustic simulator \citep{k-wave}.
This method was later extended by \citet{speckle-sos2} to include additional structures for simulating breast ultrasound images.
These studies aimed to create realistic synthetic images to serve as training data for deep learning models, but required computationally heavy simulations to propagate acoustic waves through the tissue to render an image.
Later work introduced a model of speckle as a convolution between a learned texture and a class index representing the structure \citep{tusa}.
Finally, \citet{ultrapips} found that models trained on ultrasound images served as perceptual losses that encouraged more realistic texture features.
Unlike simulation based methods, we learn speckle statistics directly from real images and carry them in the tokens, with a separate mechanism for rendering speckle.

\section{Method}

\begin{figure*}[t]
  \centering
  \includegraphics[width=\textwidth]{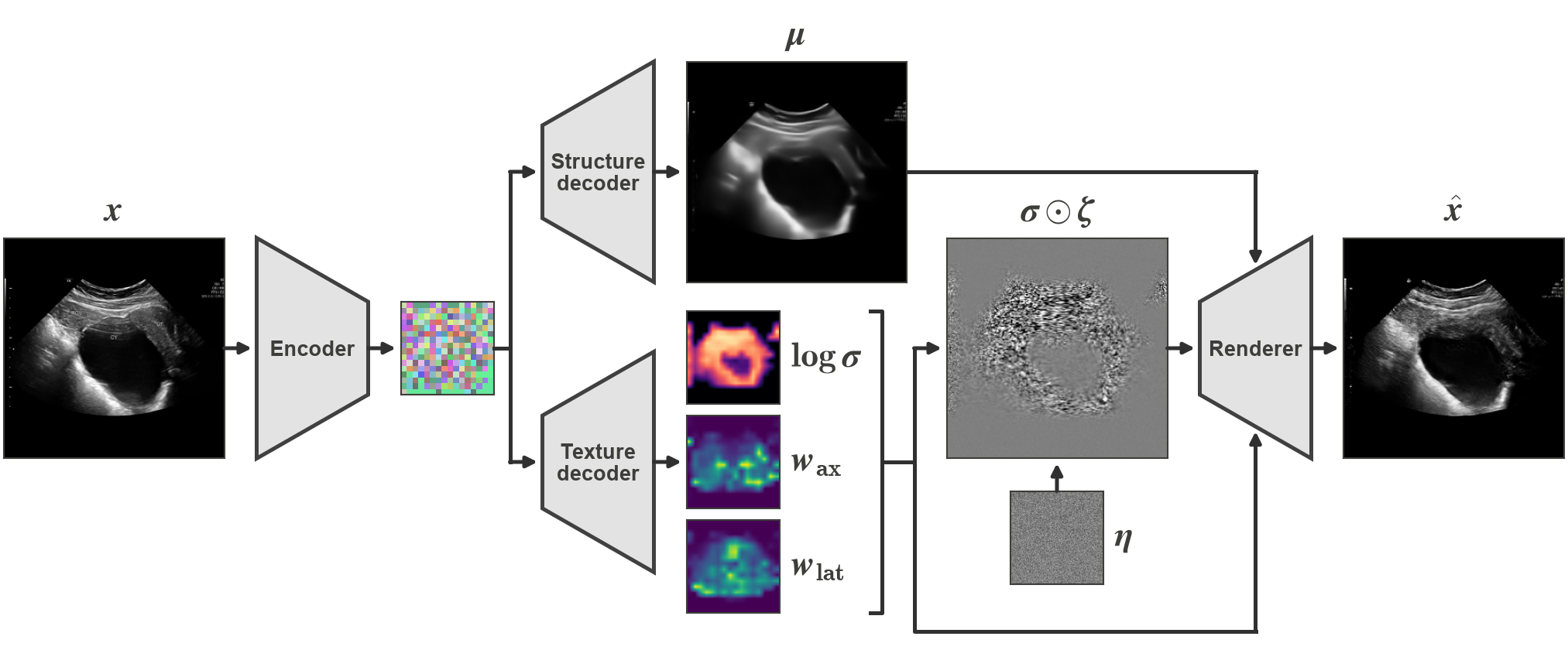}
  \caption{
    DUST.
    A $256^2$ input image $x$ is tokenized at $16^2$ resolution.
    Tokens are decoded into structure $\mu$ and texture maps $\tau$.
    Once predicted, texture maps define the speckle noise $\zeta$ according to \eqref{eq:speckle-zeta}.
    The renderer receives $\sigma \odot \zeta$ conditioned on the intermediate features of $\mu$ and the texture maps, synthesizing $\hat{x}$.
  }
  \label{fig:dust}
\end{figure*}

\subsection{Modeling Speckle Physics}
As an ultrasound wave propagates through a medium, backscattered echoes interfere with one another, producing multiplicative speckle noise.
B-mode images are log-compressed and presented in decibel scale such that the effective noise on a rendered image is additive.
Perceived speckle in ultrasound images is characterized by the scattering coefficient and density of the local tissue, while the axial and lateral sizes of its grain arise from the transducer's point spread function and the local microstructure.
We model this speckle as
\begin{equation}
    \zeta(i, j) = \sum_{u, v} G_{i,j}(u, v)\, \eta(i - u, j - v),
    \label{eq:speckle-zeta}
\end{equation}
where $G_{i,j}$ is a spatially varying Gaussian kernel with unit energy $\lVert G \rVert^2 = 1$ incorporating the transducer point spread function with local microstructure, $u$ and $v$ are row and column offsets in pixels, and $\eta(i, j) \sim \mathcal{N}(0, 1)$ is i.i.d.\ Gaussian noise.
Given the local axial and lateral widths $w_\text{ax}(i, j)$ and $w_\text{lat}(i, j)$, the kernel is the 2D Gaussian
\begin{equation}
    G_{i,j}(u, v) \propto \exp\!\left(-\frac{u^2}{2\, w_\text{ax}^2(i, j)} - \frac{v^2}{2\, w_\text{lat}^2(i, j)}\right).
    \label{eq:gaussian-kernel}
\end{equation}
The speckle is scaled by its local standard deviation $\sigma(i, j)$, which depends on the local scatterer density.
Finally, our speckle model approximates an input image $x$ by $\hat{x}$, the sum of the underlying tissue structure in the image $\mu(i, j)$ and the scaled speckle \eqref{eq:speckle-zeta}:
\begin{equation}
    \hat{x}(i, j) = \mu(i, j) + \sigma(i, j)\, \zeta(i, j).
    \label{eq:speckle-model}
\end{equation}

\subsection{Tokenizer Architecture}
All images are resized to $256^2$ resolution and linearly mapped to $[-1, 1]$.
Following the work of \citet{maskgit, muse, llamagen} we train autoencoders with a downsampling factor of 16 (f16), which compress images to a $16^2$ latent grid such that each image is represented by 256 tokens.
Tokenizers are built around the MONAI library's VQ-VAE implementation \citep{monai}.
We maintain a fixed encoder size of 20M parameters across all models and a decoder size of 25--30M parameters depending on the decoder recipe.
At the tokenizer's bottleneck, we experiment with VQ, FSQ, and LFQ quantization options at various codebook sizes from 8 to 14 bits.
The standard tokenizer is trained according to the VQGAN recipe \citep{vqgan} using combined MSE, perceptual and adversarial terms.

DUST shares the encoder and bottleneck of the standard tokenizer (\cref{fig:dust}).
Code vectors are decoded by two separate networks, one for structure and one for texture, whose outputs drive a third network, the renderer.
The structure decoder is MONAI's VQ-VAE decoder whose output is trained to create the smooth and undetailed reconstruction referred to as $\mu(i,j)$ in \eqref{eq:speckle-model}.
The texture decoder is a small CNN operating on the $16^2$ grid of code vectors and predicting $\log\sigma$, $w_\text{ax}$ and $w_\text{lat}$ for each token, each bounded to a physically plausible range by a sigmoid followed by rescaling.
Like $\mu$, the texture is decoded from the tokens and requires no tokens of its own.
Texture maps are interpolated bilinearly to $256^2$ to give $\sigma(i,j)$, $w_\text{ax}(i,j)$ and $w_\text{lat}(i,j)$.
Using the texture outputs, we synthesize structured speckle noise $\zeta(i,j)$ according to \eqref{eq:speckle-zeta} at full image resolution.
Finally, the renderer is implemented as a SPADE decoder \citep{spade} that receives $\sigma(i,j)\zeta(i,j)$ as input.
At each scale, the renderer is conditioned on the corresponding features of the structure decoder ($\mu(i,j)$ itself at full resolution) alongside the texture maps, synthesizing the reconstructed $\hat{x}$.
This feedforward renderer $R$, operating on noise, is reminiscent of a GAN generator and replaces the additive model of \eqref{eq:speckle-model} with
\begin{equation}
    \hat{x} = R\big(\mathrm{sg}(\sigma \odot \zeta);\ \mathrm{sg}(h_\mu),\ \mathrm{sg}(\tau)\big),
    \label{eq:renderer}
\end{equation}
where $h_\mu$ are the structure decoder's features at each scale, $\tau$ the texture maps, $\odot$ the element-wise product and $\mathrm{sg}(\cdot)$ the stop-gradient operator.
Since every input to $R$ is detached, the adversarial loss trains $R$ alone with $\sigma$ and the widths affected only by the texture losses.

\subsection{Training Recipe}
We collected a dataset of 1.2M open-source ultrasound images from various organs, transducers, and pathologies (38 public datasets, 19 organs; \cref{app:data}).
During training, organs are uniformly sampled to accommodate for the variable availability of different data types in open-source datasets.
We train standard tokenizers according to the VQGAN recipe \citep{vqgan}, using a combination of mean squared error (MSE), perceptual (learned perceptual image patch similarity, LPIPS \citep{lpips}), and adversarial losses in addition to the quantization loss of each quantizer.
The adversarial term uses MONAI's patch discriminator with a least-squares objective, enabled after the first 2,000 steps.
Each loss term is weighted $\lambda_\text{MSE}=1$, $\lambda_\text{LPIPS}=1$, $\lambda_\text{adv}=0.1$ and $\lambda_\text{quant}=1$.
Tokenizers are trained for 63,600 steps on 4 NVIDIA A5000 GPUs with a batch size of 24 per GPU in bf16 mixed precision.
We use the AdamW optimizer with a learning rate of $2\times10^{-4}$ decayed exponentially to $2\times10^{-6}$ during training, weight decay $10^{-4}$, and gradient norms clipped to 1, with the discriminator trained in the same step as its own parameter group.
All evaluations use an exponential moving average of the weights (decay 0.999).

Each quantizer is trained with its own quantization loss as described by its authors.
VQ uses an EMA codebook (decay 0.5) with a commitment loss ($\lambda_\text{commit}=0.25$).
Following the work of \citet{jukebox}, a mechanism to prevent codebook collapse is implemented, resetting every unused code every 200 steps to a random encoder output from the current batch.
Restarts are disabled for the final 20\% of training so that no freshly reset, untrained codes remain at the end.
FSQ uses a margin loss that penalizes encoder outputs beyond $\pm2$ before its tanh bound, where the bound saturates and passes almost no gradient \citep{piano-genie}.
LFQ uses an entropy loss ($\lambda_\text{entropy}=0.1$) to spread usage across codes and a commitment loss ($\lambda_\text{commit}=0.025$).

DUST is trained with the same data, schedule, optimizer and quantizers, but with different losses for each part of the model.
The encoder, codebook, and structure decoder are treated as a standard tokenizer with $\lambda_\text{LPIPS}=\lambda_\text{adv}=0$, with the remaining losses weighted $\lambda_\text{MSE}=100$, $\lambda_\text{quant}=10$. 
In the absence of perceptual or adversarial training, the structure output $\mu$ inherently becomes a smooth reconstruction of the input $x$ (\cref{fig:dust}).

Using the additive assumption of \eqref{eq:speckle-model}, we now define the speckle as the residual $r = x - \mathrm{sg}(\mu)$.
We use the local statistics of $r$ to supervise the outputs of the texture decoder.
For each token $k$, the texture decoder's outputs $\log\sigma_k$, $w_{\text{ax},k}$ and $w_{\text{lat},k}$ are supervised by the statistics of $r$ over the $16 \times 16$ pixel block $B_k$ represented by that token.
Let $\langle \cdot \rangle_k$ denote the mean over $B_k$, $c_k = r - \langle r \rangle_k$ the zero-mean residual, and $v_k = \langle c_k^2 \rangle_k$ its variance.
We train $\log \sigma$ to match the log standard deviation of the residual,
\begin{equation}
    \mathcal{L}_\sigma = \frac{1}{K} \sum_{k=1}^{K} \Big(\log \sigma_k - \log \sqrt{v_k}\Big)^2,
    \label{eq:loss-sigma}
\end{equation}
where $K = 256$ is the number of tokens.

The axial and lateral widths are trained to match the autocorrelation of $c_k$ at a lag of $d \in \{1, 2, 4, 8\}$ pixels with that of the Gaussian kernel $G_k$ defined in \eqref{eq:gaussian-kernel},
\begin{equation}
    \rho_k(d) = \frac{\langle c_k(i,j)\, c_k(i+d,j) \rangle_k}{v_k},
    \label{eq:rho}
\end{equation}
\begin{equation}
    \mathcal{L}_w = \frac{1}{K} \sum_{k=1}^{K} \big(\hat\rho(d; w_{\text{ax},k}, w_{\text{lat},k}) - \rho_k(d)\big)^2,
    \label{eq:loss-width}
\end{equation}
where $\rho_k$ is the measured autocorrelation of the residual and $\hat\rho$ is the autocorrelation of the Gaussian kernel \eqref{eq:gaussian-kernel} at the token's widths, corrected for  block-mean removal (\cref{eq:texture-block}).

Let $G$ be the Gaussian kernel of \eqref{eq:gaussian-kernel} with widths $w_\text{ax}$ and $w_\text{lat}$.
Speckle drawn with $G$ has the normalized autocorrelation
\begin{equation}
\label{eq:texture-block}
    A(d_i, d_j; w_\text{ax}, w_\text{lat}) = \frac{\sum_{u,v} G(u,v)\, G(u+d_i,v+d_j)}{\sum_{u,v} G(u,v)^2}.
\end{equation}
Measuring $\rho_k$ on $c_k = r - \langle r \rangle_k$ removes the variance carried by the block mean $\langle r \rangle_k$.
For speckle drawn with $G$, that share is the mean of $A$ over all pairs of pixels $p, q$ in the block, $\langle A(p - q; w_\text{ax}, w_\text{lat}) \rangle_{p,q \in B_k}$, where $p - q = (d_i, d_j)$ is the axial and lateral offset between the two pixels, so the predicted autocorrelation in \eqref{eq:loss-width} is
\begin{equation}
    \resizebox{0.9\columnwidth}{!}{$\displaystyle
    \hat\rho(d; w_\text{ax}, w_\text{lat}) = \frac{A(d, 0; w_\text{ax}, w_\text{lat}) - \langle A(p - q; w_\text{ax}, w_\text{lat}) \rangle_{p,q \in B_k}}{1 - \langle A(p - q; w_\text{ax}, w_\text{lat}) \rangle_{p,q \in B_k}}
    $}
\end{equation}

The loss and block mean removal is shown for the axial direction; the lateral term is the same with the lag along $j$.

The renderer is trained only with the least-squares patch discriminator ($\lambda_\text{adv} = 1$, from step 2,000) used in the standard tokenizer, but comparing the rendered residual $\hat{x} - \mathrm{sg}(\mu)$ with $r$.
Both residuals are given to the discriminator alongside $\mathrm{sg}(\mu)$ and $\mathrm{sg}(\tau)$, so it judges the speckle against the structure and texture it should follow.

Finally, to separate the effect of the speckle physics from that of the renderer architecture, we train a third tokenizer, hereafter referred to as SPADE.
This tokenizer is built like DUST, with the same encoder, bottleneck, structure decoder, renderer, discriminator and losses, but without the texture decoder or $\mathcal{L}_\sigma$ and $\mathcal{L}_w$.
Its renderer receives i.i.d.\ Gaussian noise $\eta$ in place of $\sigma \odot \zeta$ and is conditioned on the structure decoder's features alone, and its discriminator on $\mathrm{sg}(\mu)$ alone.

\section{Experiments}
\subsection{Token Physics}
\label{sec:physics}

\begin{figure}[t]
  \centering
  \includegraphics[width=\columnwidth]{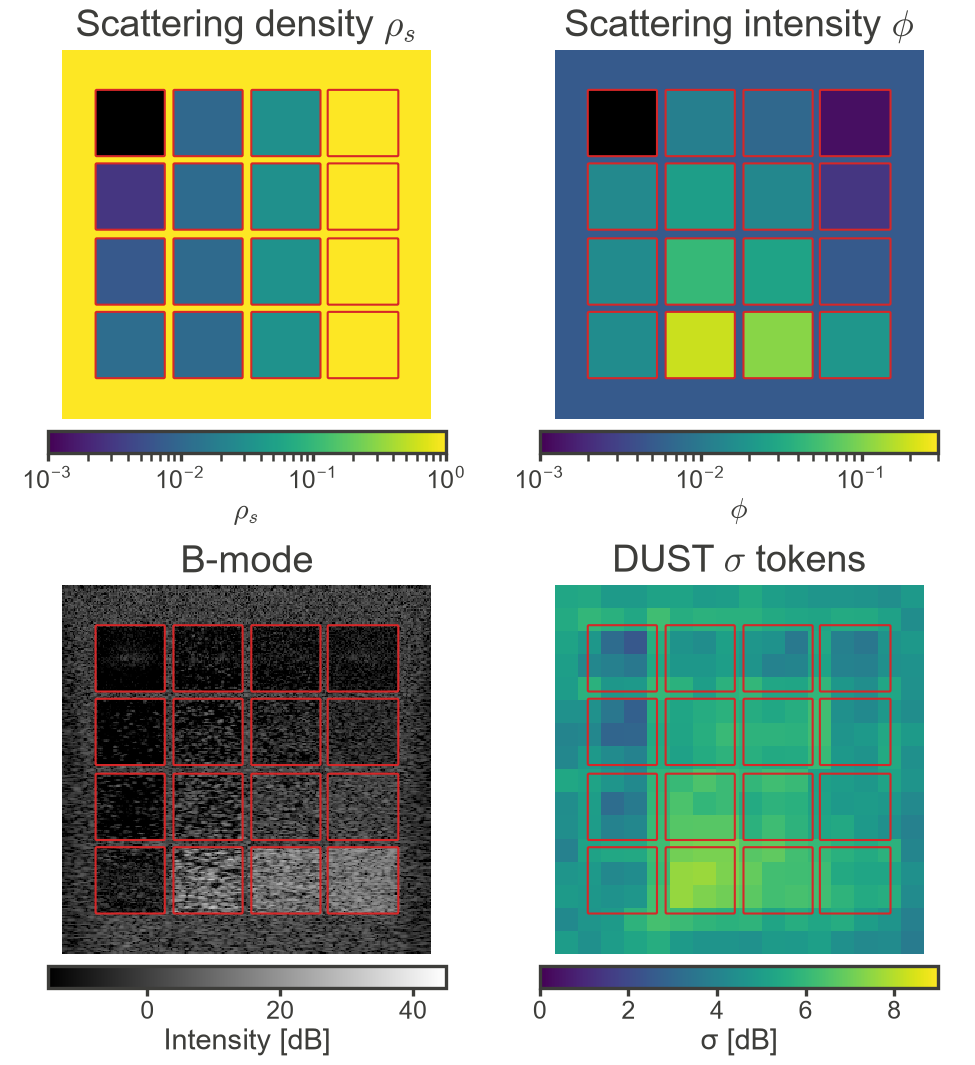}
  \caption{
    k-Wave simulation.
    Numerical phantom with varying regions of scatterer density and intensity.
    B-mode image from a linear transducer is shown alongside the $\sigma$ tokens of DUST FSQ (14 bit).
  }
  \label{fig:kwave}
\end{figure}

\begin{table}[t]
  \centering
  \caption{
      Token physics on simulated phantoms.
      Pearson's $r$ between DUST's texture tokens and reference values derived from the simulation settings (\cref{app:physics}).
  }
  \label{tab:physics}
  \footnotesize
  \setlength{\heavyrulewidth}{1.2pt}
  \input{tables/table1}
\end{table}

To evaluate whether \eqref{eq:loss-sigma} and \eqref{eq:loss-width} successfully induce physical meaning in our token maps, we generate two numerical phantoms.
The first phantom contains various combinations of scattering density and intensity.
Acoustic parameter maps are shown in \cref{fig:kwave} followed by a sample B-mode image and the $\sigma$ tokens of the 14 bit FSQ variant of DUST.
The second phantom contains homogeneous scattering properties and is used to estimate the axial and lateral grain size compared to the true physical properties.
Axial and lateral DUST tokens $w_\text{ax}, w_\text{lat}$ are compared to full width at half maximum (FWHM) approximations from the literature \citep{diagnostic-ultrasound}: $\mathrm{FWHM}_\text{ax} = \frac{N_\text{cycles} \times \lambda}{2}$ and $\mathrm{FWHM}_\text{lat} = \frac{z \times \lambda}{D}$,
where $N_\text{cycles}$ is the number of transmitted cycles, $\lambda$ is the wavelength, and $D$ is the aperture width, properties that vary among transducers in the simulation.
An acoustic k-Wave \citep{k-wave, k-wave-python} simulation is used to image these phantoms with various transducers, transmission frequencies, and speeds of sound, all at $256^2$ pixels.
We compute the correlation of the expected physical values compared to those predicted by DUST variants in \cref{tab:physics}.

We find that all of the DUST models correlate well with the expected values of $\sigma$ and $w_\text{lat}$, with LFQ quantizers slightly less correlated than the others.
Axial grain width seems to be more challenging for models to predict, suggesting that most of the codebooks are allocated to lateral grains, structures, and scattering, while axial resolution requires unique tokens to differentiate.
One explanation for this could be that the axial resolution in the data is frequently smaller than the pixel width at $256^2$, surpassing the Nyquist frequency of the spatial pixel size.
Additionally, 8 bit tokenizers are the most likely to lose physical grounding, demonstrated by the correlations of the FSQ and LFQ 8 bit variants.
Nonetheless, higher bit rate DUST models consistently achieve a correlation of 0.8 or above (with the exception of LFQ 10 bit scoring a lower axial resolution correlation) suggesting that our speckle model does succeed in approximating speckle physics to build an implicit token grounded in physical properties.

\subsection{Tokenizer Reconstruction}
\label{sec:tokenizer-reconstruction}

\begin{figure*}[t]
  \begin{subfigure}[b]{\columnwidth}
    \centering
    \includegraphics[width=\columnwidth]{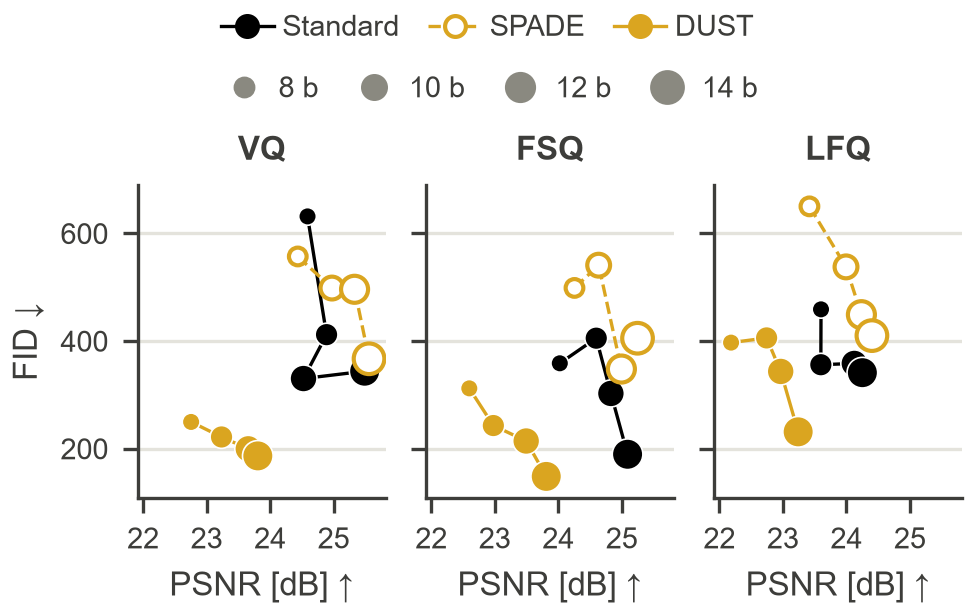}
    \caption{}
    \label{fig:reconstruction}
  \end{subfigure}\hfill
  \begin{subfigure}[b]{\dimexpr\textwidth-\columnwidth-1.5em\relax}
    \centering
    \includegraphics[width=\linewidth]{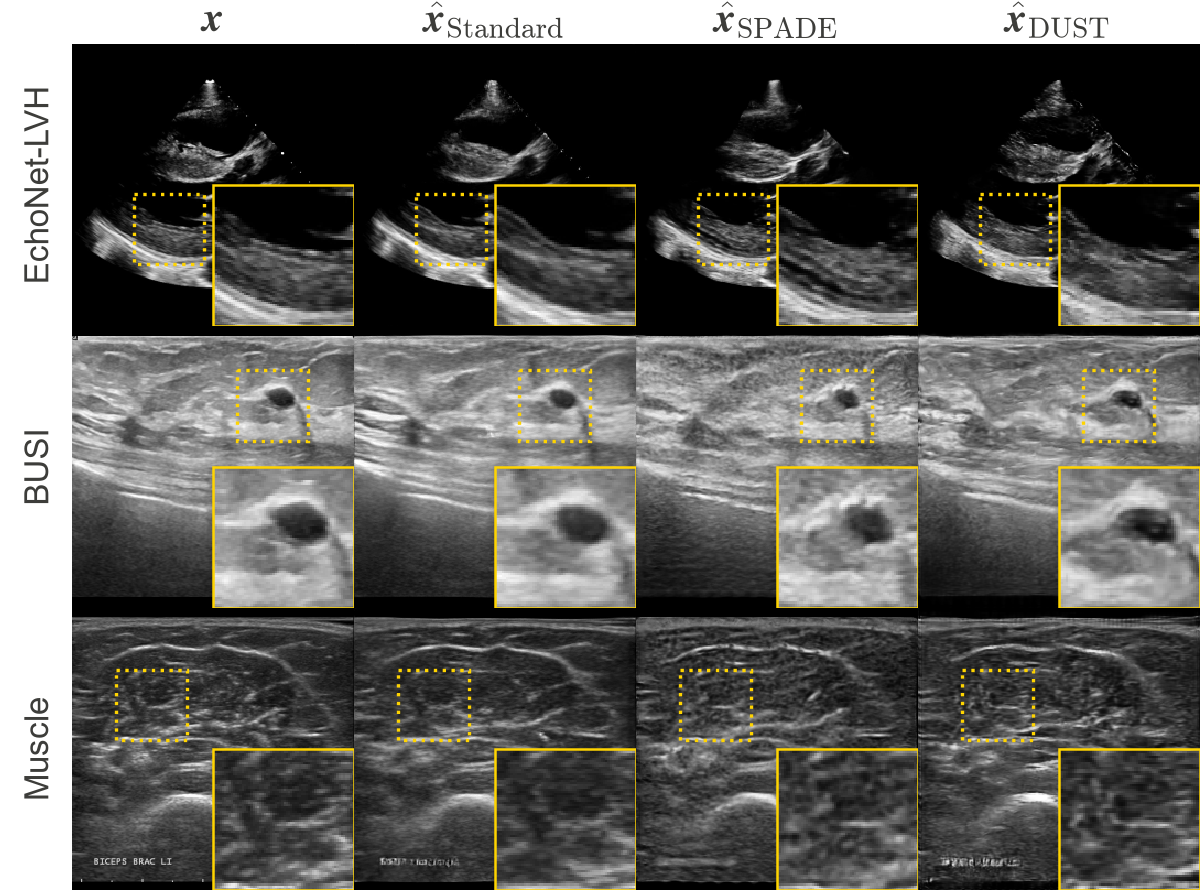}
    \caption{}
    \label{fig:appendix-recon}
  \end{subfigure}
  \caption{
    (a) Realism and fidelity on the five held-out test sets. FID (Ultrasound-CLIP, pooled over the test sets) against PSNR (mean over the test sets) of the standard, SPADE and DUST tokenizers with each quantizer, at nominal rates of 8 to 14 bits per token (marker size). Lower and to the right is better.
    (b) Reconstructions by the standard tokenizer, SPADE and DUST at FSQ 14\,b. One held-out test frame is shown per row; the dotted window is shown enlarged in the bottom-right corner.
  }

  \vspace{1.5em}
  \begin{minipage}{\textwidth}
  \settabletype
  \centering
  \caption{
        Held-out reconstruction.
        Measured bits per token and PSNR of the render (macro over the five held-out datasets, $\pm$ the standard deviation over frames).
        FID is pooled over test sets.
        Bold: the best of each column within a rate.
    }
  \label{tab:appendix-recon}
  \scriptsize
  \setlength{\tabcolsep}{2pt}
  \setlength{\heavyrulewidth}{1.2pt}
  \input{tables/appendix_recon_8_10}\hspace{1.5em}\input{tables/appendix_recon_12_14}
  \end{minipage}
\end{figure*}

Five held-out test sets are used to measure the reconstruction and realism of the standard, SPADE, and DUST tokenizers (\cref{app:test-data}).
Each tokenizer is trained at nominal rates of 8 to 14 bits per token.
Reconstruction is measured in PSNR [dB], and realism with Fr\'echet Inception Distance (FID).
We compute FID with the UltraPIPS library on Ultrasound-CLIP features \citep{ultrapips, ultrasound-clip}, an in-domain encoder, as has been done in other medical image generation projects \citep{ct-vae}.
Results are plotted in \cref{fig:reconstruction} and reported in \cref{tab:appendix-recon} alongside the measured bit rate, defined as the empirical entropy of the code indices.
Reconstructions of a single test frame from three of the test sets are shown per tokenizer in \cref{fig:appendix-recon}.

Across quantizers and nominal bit rates, the standard tokenizer consistently scores about 1--2\,dB higher than DUST in PSNR, but DUST creates more realistic images (lower FID) at 11 of the 12 settings (with the exception of the 10 bit LFQ).
It does so at the fewest measured bits per token of the three tokenizers at every setting, 0.06--0.79 bits below the standard tokenizer (\cref{tab:appendix-recon}).
This result is well-described by the perception--distortion tradeoff \citep{perception-distortion} and is an intuitive result of DUST's architecture.
DUST's stochastic renderer draws its own speckle, and the texture losses \cref{eq:loss-sigma,eq:loss-width} reward matching local statistics rather than individual pixels.
The SPADE ablation scores comparably to the standard tokenizer in PSNR, but its FID is worse than DUST's at all 12 settings and worse than the standard tokenizer's at 11.
A matched architecture with stochastic rendering alone does not reproduce DUST's realism, which can therefore be attributed to its texture pathway.

In the following sections, we will focus on the FSQ tokenizer, whose DUST variant achieved the best realism (lowest FID) under our training regimen.
We will analyze this tokenizer at its maximal and minimal bit rates.

\subsection{Conditional Image Generation}
\label{sec:image-generation}

\begin{figure*}[b]
  \centering
  \includegraphics[width=\textwidth]{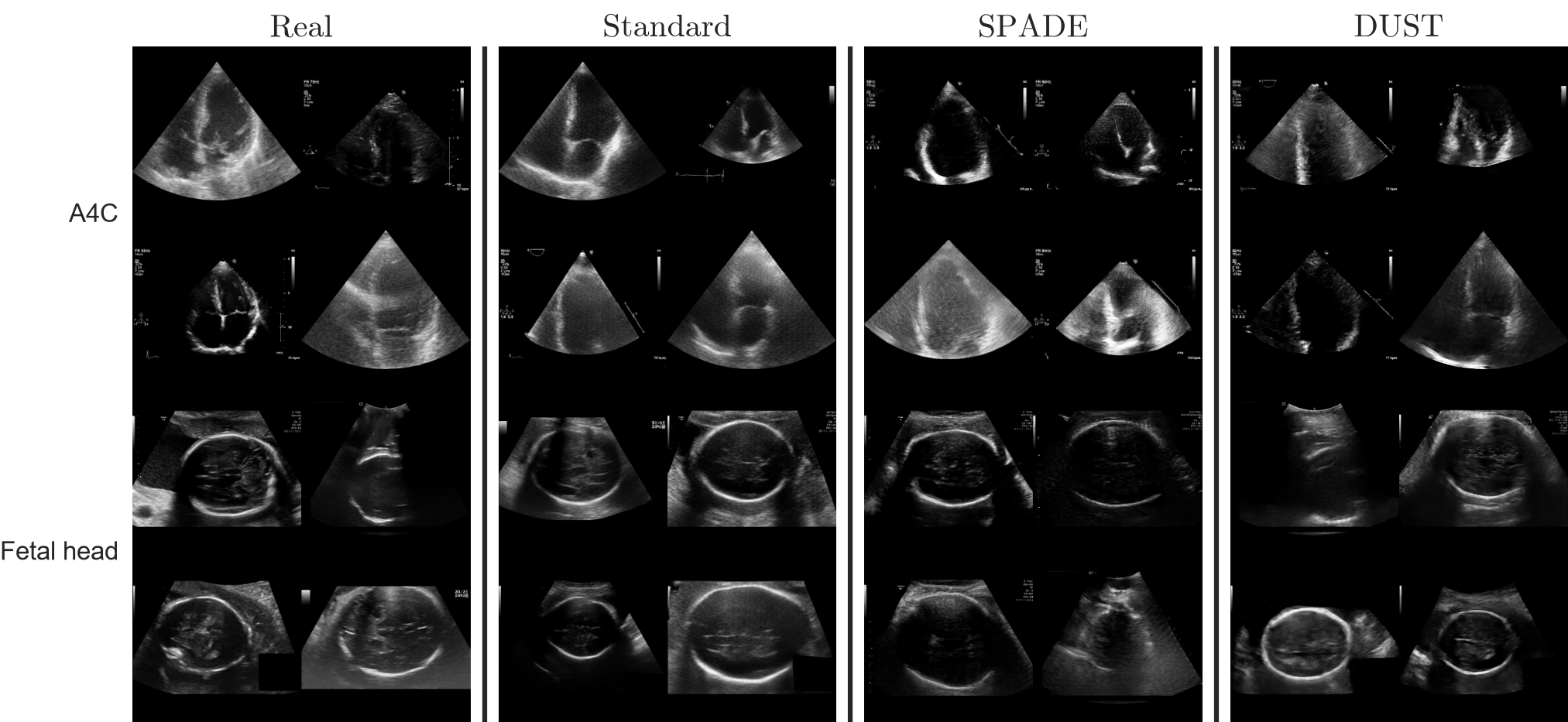}
  \caption{
    Class-conditional generation.
    Held-out real frames (left) and frames generated by masked diffusion models trained with standard, SPADE and DUST tokenizers (FSQ, 14 bits per token).
    Four samples shown per class for two of the 41 organ and view classes.
    Additional classes shown in \cref{app:generation}.
  }
  \label{fig:generation}
\end{figure*}

Next, we train masked diffusion models for conditional image generation.
Each model is a diffusion transformer \citep{dit} with 16 layers of width 512 and 8 attention heads operating on the $16^2$ token grid of its tokenizer, one token per position (patch size 1), with the class injected through adaLN-Zero.
Models are conditioned on one of 41 organ and view classes (e.g.\ Heart / A4C, Fetus / Fetal Head, Thyroid) and trained for each tokenizer (standard, SPADE and DUST each at FSQ 8 bit and 14 bit).
Tokens enter through the tokenizer's frozen code vectors, a learned mask vector stands in at masked positions, and a linear head predicts the code index (76M parameters at 8 bit, 84M at 14 bit).
Diffusion models are trained according to the MaskGIT recipe \citep{maskgit} using a cosine schedule, dropout of $0.1$ and cross-entropy loss with label smoothing of $0.1$ on the masked tokens.
We train with classifier-free guidance \citep{cfg} and drop the class condition for 10\% of frames.
We use AdamW with learning rate $10^{-4}$, betas (0.9, 0.96), weight decay 0.045, 5k warmup steps and a constant rate thereafter, a batch of 256 frames for 600k steps, and an exponential moving average of the weights (0.999) for sampling.
Training frames are drawn uniformly over studies.

\begin{table}[b]
  \centering
  \caption{
      FID of diffusion models on class-conditional generation and inpainting (lower is better).
      Bold: the lowest of each task at given bit rate.
  }
  \label{tab:diffusion}
  \footnotesize
  \setlength{\tabcolsep}{3pt}
  \setlength{\heavyrulewidth}{1.2pt}
  \input{tables/table2}
\end{table}

At inference time, frames are generated in 64 steps, 4 tokens per step, with values drawn from the full guided softmax (temperature 1) and the most confident kept under Gumbel noise on the confidence annealed from 4.5 to 0.
The guidance scale rises on a cosine from 1 at the first step to 2 at the last \citep{cfg-schedule}.
Class conditioned generation is scored with FID on held-out files of the training datasets using up to 100 files per class depending on how many were available, compared to an equal number of generated frames per class for a total of 3,412 real and 3,412 synthetic frames.
Generated frames of two of the classes are shown in \cref{fig:generation}, with additional examples in \cref{fig:appendix-generation,fig:appendix-generation-2}.

\begin{table*}[b]
  \centering
  \caption{
      Quality comparison of original and generated videos on EchoNet-LVH.
      Bold: the best of each metric at given bit rate.
  }
  \label{tab:video}
  \footnotesize
  \setlength{\tabcolsep}{3pt}
  \setlength{\heavyrulewidth}{1.2pt}
  \input{tables/table3}
\end{table*}

\begin{figure}[t]
  \centering
  \includegraphics[width=\columnwidth]{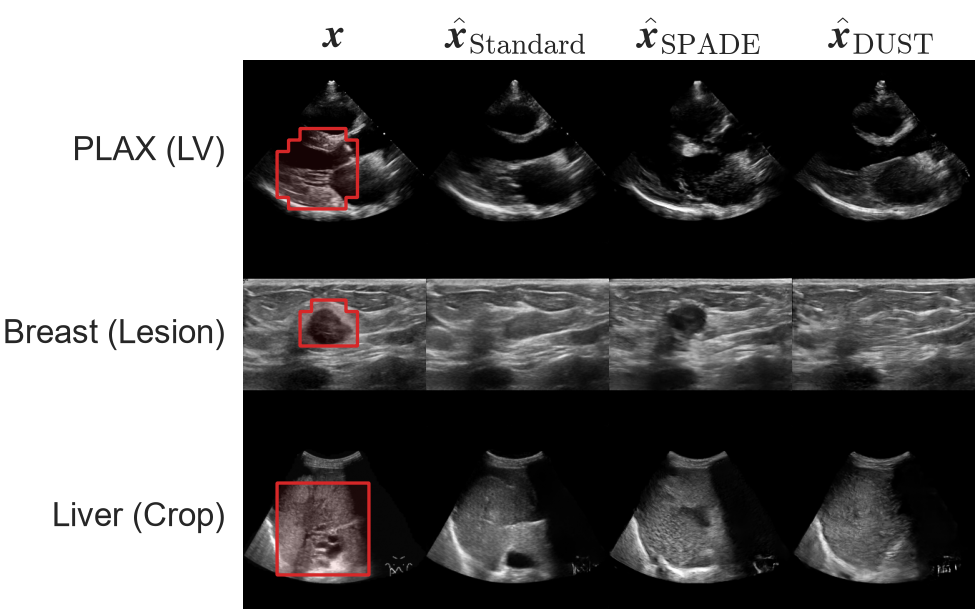}
  \caption{
    Inpainting.
    Sample frame per task ($\boldsymbol{x}$, masked tokens outlined in red): the left ventricle in EchoNet-LVH (PLAX), lesion in BUSI and a random crop in US-Liver.
    Masked tokens are redrawn by diffusion models over the standard, SPADE and DUST tokenizers (FSQ, 14 bits per token).
  }
  \label{fig:inpainting}
\end{figure}

We further evaluate class-conditioned diffusion models on inpainting tasks using our test sets.
For EchoNet-LVH, the data is provided with a measurement of the left ventricular width.
We use this as the minor axis of an ellipse and define a perpendicular major axis that is $\times 1.5$ longer.
This ellipse is cropped from the image and filled with mask tokens for the diffusion model to unmask.
In the BUSI dataset we use the provided tumor segmentations to mask the tumors.
Finally, in the liver dataset, we crop a random square region.
One inpainted frame per task is shown in \cref{fig:inpainting}.

Inpainting is scored by FID on Ultrasound-CLIP between the inpainted frames and the real ones, pooled over the three tasks.
FID scores of inpainting and conditional generation are reported in \cref{tab:diffusion}.

Models trained on DUST tokens score equal or better FID at both low and high rates in both class conditioned generation and inpainting.
At 8 bits, the standard tokenizer model is far behind DUST and SPADE in class-conditional generation, but scores just better than DUST at inpainting.
At 14 bits, SPADE models fall clearly behind the other tokenizers, with DUST beating the standard tokenizer to achieve the best FID scores.

\subsection{Video Generation}
\label{sec:video-generation}

\begin{figure*}[t]
  \centering
  \includegraphics[width=\textwidth]{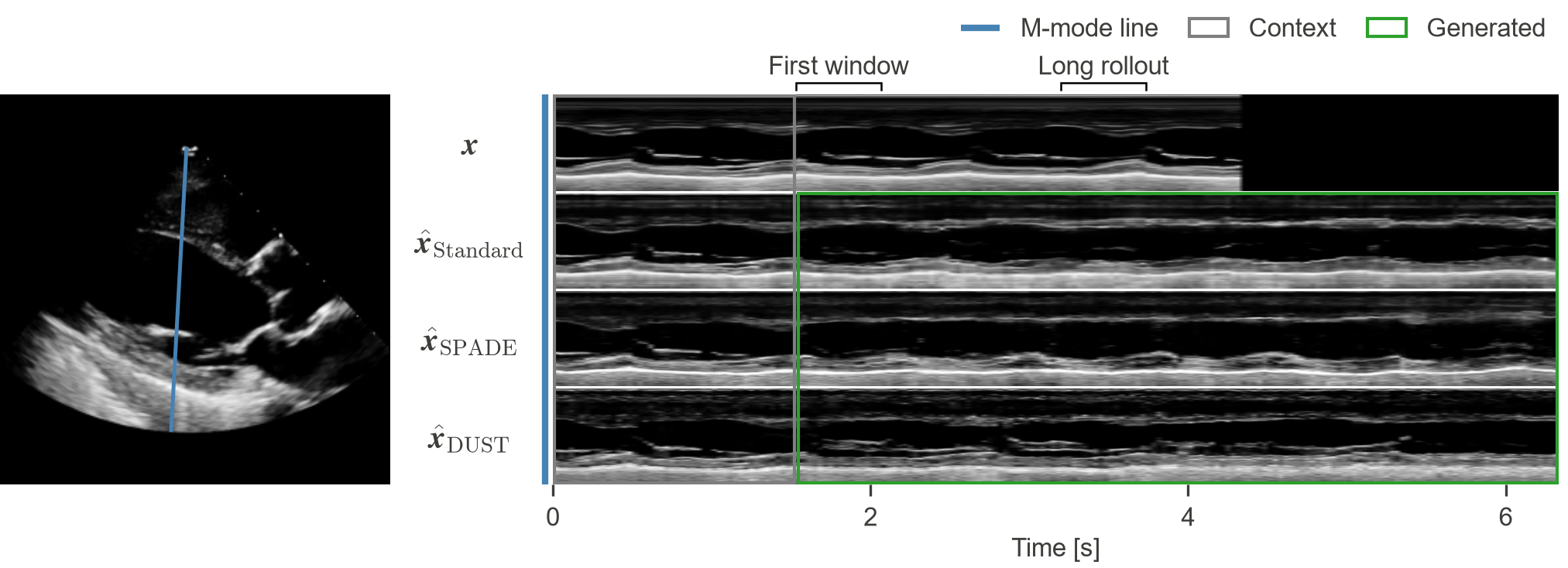}
  \caption{
    Video generation.
    Left: first frame of a held-out EchoNet-LVH clip with an M-mode line through the left ventricle (blue).
    Right: generated M-mode images from autoregressive models trained with each tokenizer.
    M-mode ultrasound shows the intensity along a selected line (blue) over time.
    Each row is selected from the same line placed along the real clip ($\boldsymbol{x}$), which ends at 4.3\,s (black thereafter).
  }
  \label{fig:mmode}
\end{figure*}

Finally, we train autoregressive models on cardiac video sequences from EchoNet-LVH.
We train on the training split and evaluate on the joint validation and test splits as defined by the authors.
We divide video generation into two subtasks: keyframe creation and infill.
We chose this method because we found that at the 30+ Hz typical of echocardiograms, frame-to-frame motion in cardiac cine loops was small compared to the frame-to-frame jitter of the tokens across tokenizers, such that models optimized the loss function easily by copying the previous frame.
Each cardiac cine loop is downsampled to 10 Hz, creating keyframes with large motion and allowing more cardiac cycles to enter the autoregressive model's context window.
A VideoGPT-style autoregressive transformer \citep{videogpt} is trained with each of the frozen FSQ tokenizers at 8 bit and 14 bit rates.
The model is a causal transformer with 24 layers of width 768 and 12 attention heads that reads the tokens of each frame in raster order, frame by frame.
As in the diffusion models, tokens enter through the tokenizer's frozen code vectors, and a linear head predicts the next code index (171M parameters at 8 bit, 182M at 14 bit).
The model is permitted a context window of 16 keyframes (1.6 seconds at 10 Hz).
Infill is performed by a second autoregressive model of the same architecture and size that receives two consecutive keyframes (100\,ms apart) and produces the two 30 Hz frames in between them.
Both models are trained with cross-entropy on the predicted frames' tokens, using AdamW with learning rate $3\times10^{-4}$, betas (0.9, 0.95), weight decay 0.1, 1k warmup steps followed by exponential decay to $3\times10^{-6}$, and gradient norms clipped to 1.
Each is trained on the training split of EchoNet-LVH for 10k steps on 4 NVIDIA A5000 GPUs in fp16 mixed precision, with a batch size of 48 context windows per step for the keyframe model and 128 for the infill model, and evaluated from the final checkpoint.
An M-mode of one held-out clip and its rollouts by the models is shown in \cref{fig:mmode}.

Diagnostic ultrasound has well defined criteria for video quality.
We measure the quality of generated videos using EchoQuality \citep{echoquality}, an open-source model trained to analyze cardiac cines and grade their diagnostic quality as either ``low'', ``medium'', or ``high''.
We perform two measurements on the test set, each comparing a generated window with the real clip at the same times: immediately after the context ``first window'' and past 3.2\,s, once the context holds only synthetic frames ``long rollout''.
In the latter case, only 432 clips of the test set are long enough to be scored.
We compute Cohen's kappa $\kappa$ between the EchoQuality predictions and additionally compute for each clip the softmax expectation and its $R^2$ about the identity $y=x$, each with a 95\% confidence interval computed with a 1000-resample bootstrap across the test set (\cref{tab:video}).
Finally, we compute FID using the encoding of EchoPrime \citep{echoprime}, a powerful clinical video model for echocardiogram analysis.
To maintain stability of the FID calculation, we compare ``first window'' and ``long rollout'' clips to the initial frames of each video, so that all test set videos contribute to the calculation.

\Cref{tab:video} suggests that DUST tokenization and generation best reproduces the real clips' EchoQuality scores in every setting, with the highest $\kappa$ and $R^2$.
The first generated window after the end of the context is easier, and all models start with better scores.
After a long rollout the context window is full of synthetic frames, lowering all measurements.
Surprisingly, SPADE achieves the best FID at all four settings followed by DUST, while it is the worst at both $\kappa$ and $R^2$.
This suggests that its images are more realistic but may change their clinical content.
The advantage of a larger codebook is evident as the synthetic cines created with 14 bit codebooks score much better with respect to the real video quality.

\section{Conclusion}

In this paper, we introduced DUST, a discrete ultrasound tokenizer with tokens grounded in speckle statistics.
We showed that in a controlled environment, DUST tokens correlated with physical values and created equally or more realistic images and videos while reducing the bit rate of tokens.
This came at a cost of 1--2\,dB in reconstruction, as described by the perception--distortion tradeoff.
We also showed that this lower bit rate and improved realism were a result of our texture pathway through the architectural SPADE ablation.
Further work is needed to validate DUST on additional video and 3D datasets, compare the physics mechanisms to real-world experiments beyond k-Wave simulations, and explore higher resolution images where axial resolution can be more expressive.
Finally, further work is needed to study the impact of DUST on VLMs or other types of generative models.

\bibliography{dust,data}
\bibliographystyle{icml2027}

\newpage
\appendix
\onecolumn
\counterwithin{equation}{section}
\counterwithin{figure}{section}
\counterwithin{table}{section}
\renewcommand{\thefigure}{\thesection\arabic{figure}}
\renewcommand{\thetable}{\thesection\arabic{table}}
\renewcommand{\theHfigure}{\thesection\arabic{figure}}
\renewcommand{\theHtable}{\thesection\arabic{table}}
\clearpage
\raggedbottom

\section{Token Physics on Simulated Phantoms}
\label{app:physics}
This section describes how the reference values of \cref{tab:physics} are obtained.
Each of them follows from the settings of the simulation alone, without measurements on the simulated images.

\paragraph{Simulation.}
Two phantoms, one of uniform dense scatterers and one of regions with different scatterer densities and strengths, are imaged with a linear, a curved and a phased array, each at three transmit frequencies at one speed of sound and at the lowest frequency at two further speeds of sound, giving 15 acquisitions per phantom.
Channel data are simulated with k-Wave \citep{k-wave, k-wave-python} and beamformed by delay-and-sum with a receive aperture of fixed width at every depth.
The envelope is log-compressed over a fixed range of 60\,dB and beamformed at $256^2$ pixels, the input size of the tokenizer.

\paragraph{Axial and lateral widths.}
The axial resolution of a pulse-echo image is set by the length of the transmitted pulse, and the lateral resolution of an aperture of fixed width grows in proportion to depth; both scale with the wavelength \citep{diagnostic-ultrasound}.
The size of the speckle grain follows the resolution in each direction \citep{speckle-statistics}.
The axial reference is a property of the transmission and as such has one value per image, compared with the mean axial token of the uniform phantom.
The lateral reference is linear with depth and is compared with the mean lateral token of each row of tokens.
A token width is the width of the kernel that shapes the rendered noise, not a resolution, so the two are compared by Pearson's $r$ and not by their values.

\paragraph{Speckle amplitude.}
When a resolution cell holds many scatterers, the echo envelope is Rayleigh distributed \citep{speckle-statistics}, and after log compression its standard deviation is a constant that does not depend on the brightness of the tissue \citep{log-compressed-envelope}.
When a resolution cell holds only a few scatterers, the envelope follows the K distribution \citep{k-distribution, k-distribution-ultrasound}, and the standard deviation of the log-compressed envelope grows as the number of scatterers per resolution cell falls, still independent of the backscattered energy \citep{log-compressed-envelope}.
The reference for $\sigma$ is this standard deviation, computed for every region of the density phantom.
The number of scatterers per resolution cell is the region's scatterer density times the axial and lateral resolutions above.
The corresponding K-distributed envelope is log-compressed at the region's brightness and limited to the display range, since a dark region partly falls below the black level of the display, which lowers its standard deviation.
The $\sigma$ tokens of each region are compared with this reference by Pearson's $r$ over all regions that contain scatterers, 185 in total over the 15 acquisitions.

\clearpage
\section{Training Data}
\label{app:data}
\Cref{tab:appendix-data} lists the datasets the tokenizers are trained on.
Every frame is converted to grayscale and resized with zero padding to $256^2$.

\begin{table}[H]
  \centering
  \caption{
      Training datasets, grouped by organ.
      Files are single images, video clips or 3D volumes; frames are counted over all of them.
      Probe as stated by each dataset's source (--: not stated; Mixed: several scanners and probe types).
  }
  \label{tab:appendix-data}
  \scriptsize
  \setlength{\heavyrulewidth}{1.2pt}
  \input{tables/appendix_data}
\end{table}

\section{Test Data}
\label{app:test-data}
\Cref{tab:appendix-test-data} lists the held-out test datasets, none of which the tokenizers are trained on.

\begin{table}[H]
  \centering
  \caption{
      Held-out test datasets.
      Files are video clips (EchoNet-LVH) or single images (Radboud Muscle: one image per subject); frames are counted over all of them.
      Probe as stated by each dataset's source (--: not stated).
  }
  \label{tab:appendix-test-data}
  \scriptsize
  \setlength{\heavyrulewidth}{1.2pt}
  \input{tables/appendix_test_data}
\end{table}

\section{Class-Conditional Generation}
\label{app:generation}
\begin{figure}[H]
  \centering
  \includegraphics[width=\textwidth]{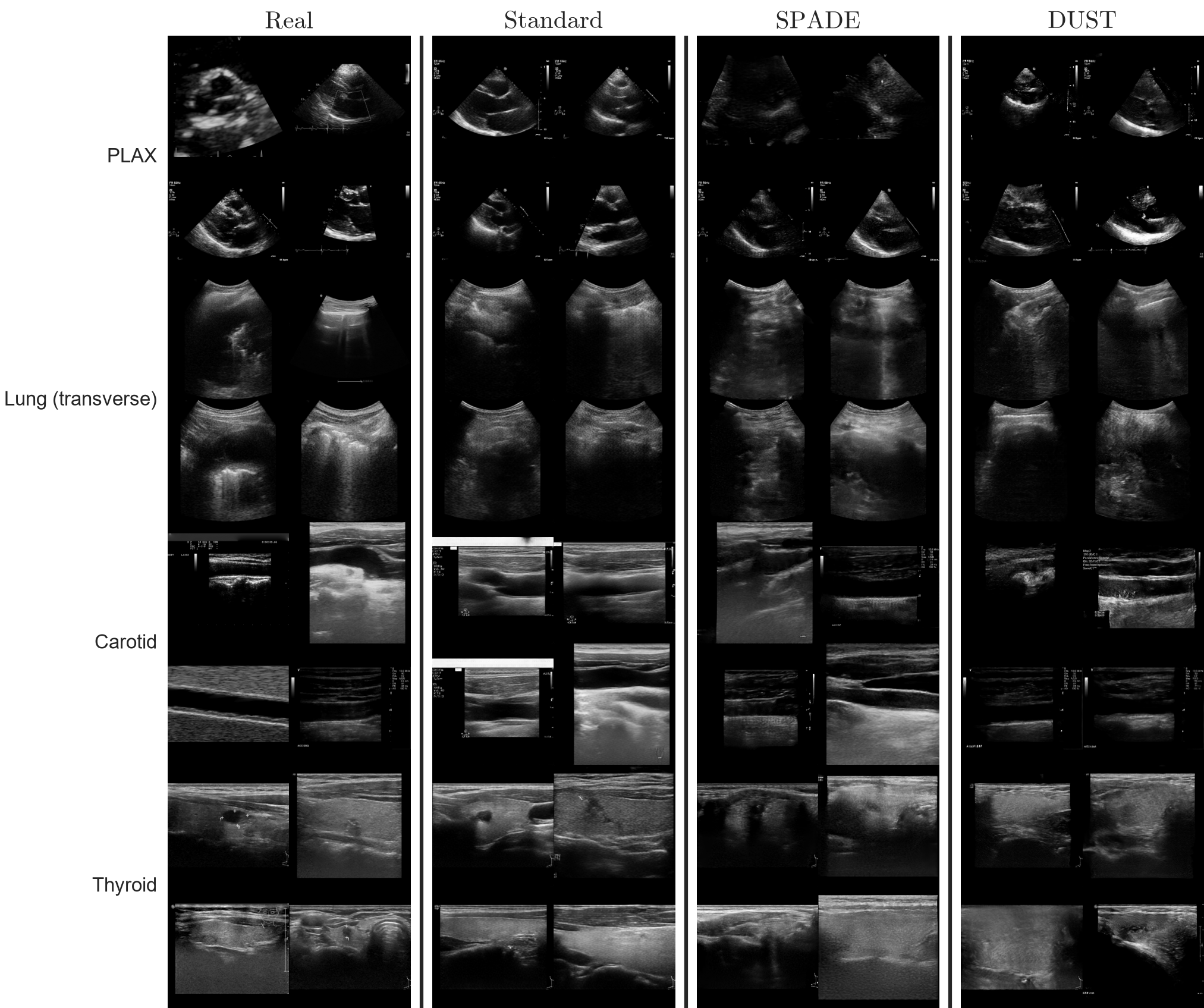}
  \caption{
          Class-conditional generation for four additional classes of the 41 organ and view classes.
          Held-out real frames (left) and frames generated by masked diffusion models trained with standard, SPADE and DUST tokenizers (FSQ, 14 bits per token).
      }
  \label{fig:appendix-generation}
\end{figure}

\begin{figure}[H]
  \centering
  \includegraphics[width=\textwidth]{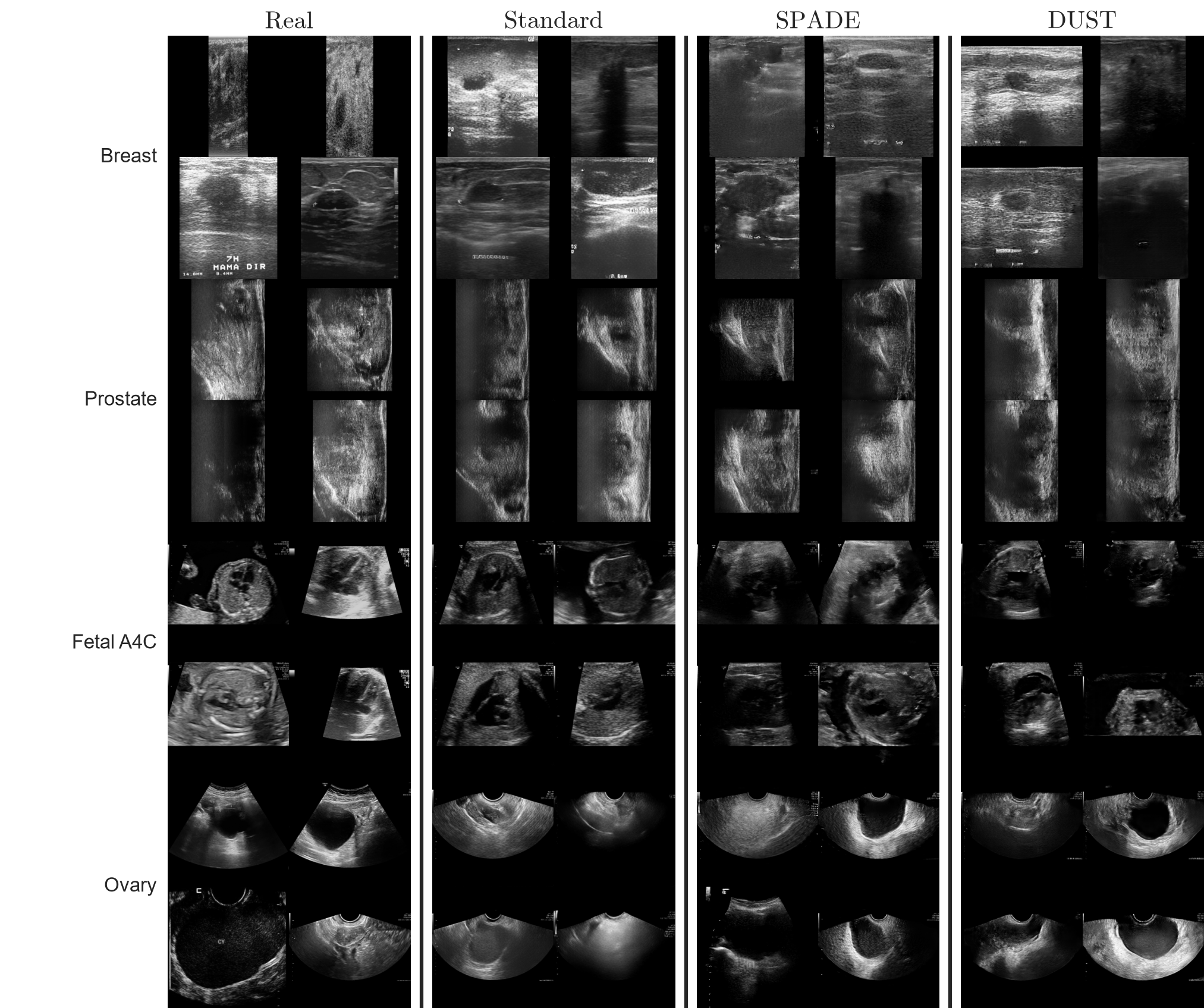}
  \caption{
      Class-conditional generation, continued from \cref{fig:appendix-generation}, for an additional four classes.
      }
  \label{fig:appendix-generation-2}
\end{figure}

\Cref{fig:appendix-generation,fig:appendix-generation-2} show additional real and generated examples from eight of the 41 organ and view classes to supplement those shown in \cref{fig:generation}.

\end{document}

%% file: tables/table1.tex
\begin{tabular}{llccc}
\toprule
Quantizer & Bits & $r_{\sigma}$ & $r_{w_\text{ax}}$ & $r_{w_\text{lat}}$ \\
\midrule[\heavyrulewidth]
\multirow{4}{*}{VQ} & 8 & $0.90$ & $0.91$ & $0.92$ \\
 & 10 & $0.90$ & $0.83$ & $0.94$ \\
 & 12 & $0.88$ & $0.87$ & $0.95$ \\
 & 14 & $0.89$ & $0.90$ & $0.95$ \\
\midrule
\multirow{4}{*}{FSQ} & 8 & $0.89$ & $-0.55$ & $0.94$ \\
 & 10 & $0.91$ & $0.83$ & $0.95$ \\
 & 12 & $0.91$ & $0.88$ & $0.96$ \\
 & 14 & $0.89$ & $0.88$ & $0.94$ \\
\midrule
\multirow{4}{*}{LFQ} & 8 & $0.85$ & $0.75$ & $0.73$ \\
 & 10 & $0.88$ & $0.61$ & $0.94$ \\
 & 12 & $0.88$ & $0.93$ & $0.94$ \\
 & 14 & $0.82$ & $0.94$ & $0.93$ \\
\bottomrule
\end{tabular}

%% file: tables/appendix_recon_8_10.tex
\begin{tabular}{cccccc}
\toprule
Rate & Quantizer & Tokenizer & Bits / token $\downarrow$ & PSNR [dB] $\uparrow$ & FID $\downarrow$ \\
\midrule[\heavyrulewidth]
\multirow{9}{*}{8\,b} & \multirow{3}{*}{VQ} & Standard & $7.26$ & {\boldmath$24.6 \pm 2.1$} & $632$ \\
 &  & SPADE & $7.01$ & $24.4 \pm 1.9$ & $557$ \\
 &  & DUST & {\boldmath$6.92$} & $22.8 \pm 2.2$ & {\boldmath$250$} \\
\cmidrule(l){2-6}
 & \multirow{3}{*}{FSQ} & Standard & $7.38$ & $24.0 \pm 2.1$ & $359$ \\
 &  & SPADE & $7.12$ & $24.3 \pm 1.9$ & $499$ \\
 &  & DUST & $7.07$ & $22.6 \pm 2.1$ & $312$ \\
\cmidrule(l){2-6}
 & \multirow{3}{*}{LFQ} & Standard & $7.73$ & $23.6 \pm 2.1$ & $459$ \\
 &  & SPADE & $7.78$ & $23.4 \pm 1.9$ & $650$ \\
 &  & DUST & $7.67$ & $22.2 \pm 2.0$ & $397$ \\
\midrule[\heavyrulewidth]
\multirow{9}{*}{10\,b} & \multirow{3}{*}{VQ} & Standard & $8.69$ & $24.9 \pm 2.0$ & $412$ \\
 &  & SPADE & $8.62$ & {\boldmath$25.0 \pm 2.0$} & $499$ \\
 &  & DUST & {\boldmath$8.29$} & $23.2 \pm 2.1$ & {\boldmath$222$} \\
\cmidrule(l){2-6}
 & \multirow{3}{*}{FSQ} & Standard & $9.15$ & $24.6 \pm 2.1$ & $405$ \\
 &  & SPADE & $9.09$ & $24.6 \pm 2.0$ & $541$ \\
 &  & DUST & $8.93$ & $23.0 \pm 2.1$ & $243$ \\
\cmidrule(l){2-6}
 & \multirow{3}{*}{LFQ} & Standard & $9.58$ & $23.6 \pm 2.1$ & $356$ \\
 &  & SPADE & $9.67$ & $24.0 \pm 2.0$ & $538$ \\
 &  & DUST & $9.46$ & $22.7 \pm 2.1$ & $406$ \\
\bottomrule
\end{tabular}

%% file: tables/appendix_recon_12_14.tex
\begin{tabular}{cccccc}
\toprule
Rate & Quantizer & Tokenizer & Bits / token $\downarrow$ & PSNR [dB] $\uparrow$ & FID $\downarrow$ \\
\midrule[\heavyrulewidth]
\multirow{9}{*}{12\,b} & \multirow{3}{*}{VQ} & Standard & $10.38$ & $24.5 \pm 2.1$ & $330$ \\
 &  & SPADE & $10.02$ & {\boldmath$25.3 \pm 2.1$} & $496$ \\
 &  & DUST & {\boldmath$9.85$} & $23.7 \pm 2.0$ & {\boldmath$200$} \\
\cmidrule(l){2-6}
 & \multirow{3}{*}{FSQ} & Standard & $10.96$ & $24.8 \pm 2.1$ & $303$ \\
 &  & SPADE & $10.82$ & $25.0 \pm 2.1$ & $348$ \\
 &  & DUST & $10.29$ & $23.5 \pm 2.1$ & $214$ \\
\cmidrule(l){2-6}
 & \multirow{3}{*}{LFQ} & Standard & $11.41$ & $24.1 \pm 2.0$ & $358$ \\
 &  & SPADE & $11.57$ & $24.2 \pm 2.0$ & $449$ \\
 &  & DUST & $11.29$ & $23.0 \pm 2.1$ & $344$ \\
\midrule[\heavyrulewidth]
\multirow{9}{*}{14\,b} & \multirow{3}{*}{VQ} & Standard & $11.24$ & $25.5 \pm 2.0$ & $344$ \\
 &  & SPADE & $10.88$ & {\boldmath$25.6 \pm 2.0$} & $367$ \\
 &  & DUST & {\boldmath$10.82$} & $23.8 \pm 2.1$ & $187$ \\
\cmidrule(l){2-6}
 & \multirow{3}{*}{FSQ} & Standard & $12.34$ & $25.1 \pm 2.1$ & $190$ \\
 &  & SPADE & $12.18$ & $25.2 \pm 2.0$ & $405$ \\
 &  & DUST & $11.55$ & $23.8 \pm 2.0$ & {\boldmath$148$} \\
\cmidrule(l){2-6}
 & \multirow{3}{*}{LFQ} & Standard & $13.10$ & $24.3 \pm 2.1$ & $341$ \\
 &  & SPADE & $13.34$ & $24.4 \pm 2.0$ & $410$ \\
 &  & DUST & $12.93$ & $23.2 \pm 2.1$ & $231$ \\
\bottomrule
\end{tabular}

%% file: tables/table2.tex
\begin{tabular}{lcccc}
\toprule
 & \multicolumn{2}{c}{FSQ 8\,bit} & \multicolumn{2}{c}{FSQ 14\,bit} \\
\cmidrule(lr){2-3} \cmidrule(lr){4-5}
Tokenizer & Class-cond. & Inpainting & Class-cond. & Inpainting \\
\midrule[\heavyrulewidth]
Standard & $194$ & {\boldmath$312$} & $212$ & $209$ \\
SPADE & $179$ & $353$ & $255$ & $254$ \\
DUST & {\boldmath$161$} & $313$ & {\boldmath$204$} & {\boldmath$200$} \\
\bottomrule
\end{tabular}

%% file: tables/table3.tex
\begin{tabular*}{\textwidth}{@{\extracolsep{\fill}}llcccccc@{}}
\toprule
 & & \multicolumn{3}{c}{First window} & \multicolumn{3}{c}{Long rollout} \\
\cmidrule(lr){3-5} \cmidrule(lr){6-8}
Rate & Tokenizer & \shortstack{$\kappa$ $\uparrow$\\{\scriptsize $n = 1{,}413$}} & \shortstack{$R^2$ $\uparrow$\\{\scriptsize $n = 1{,}413$}} & \shortstack{FID $\downarrow$\\{\scriptsize $n = 1{,}480$}} & \shortstack{$\kappa$ $\uparrow$\\{\scriptsize $n = 432$}} & \shortstack{$R^2$ $\uparrow$\\{\scriptsize $n = 432$}} & \shortstack{FID $\downarrow$\\{\scriptsize $n = 1{,}480$}} \\
\midrule
\multirow{3}{*}{8\,bit} & Standard & $0.53$ {\scriptsize $[0.50, 0.56]$} & $0.27$ {\scriptsize $[0.20, 0.33]$} & $441$ & $0.47$ {\scriptsize $[0.41, 0.54]$} & $0.04$ {\scriptsize $[-0.13, 0.18]$} & $469$ \\
 & SPADE & $0.41$ {\scriptsize $[0.38, 0.44]$} & $-0.11$ {\scriptsize $[-0.20, -0.02]$} & {\boldmath$267$} & $0.36$ {\scriptsize $[0.30, 0.42]$} & $-0.34$ {\scriptsize $[-0.55, -0.17]$} & {\boldmath$284$} \\
 & DUST & {\boldmath$0.62$} {\scriptsize $[0.59, 0.66]$} & {\boldmath$0.50$} {\scriptsize $[0.46, 0.55]$} & $312$ & {\boldmath$0.59$} {\scriptsize $[0.53, 0.64]$} & {\boldmath$0.41$} {\scriptsize $[0.31, 0.51]$} & $320$ \\
\midrule
\multirow{3}{*}{14\,bit} & Standard & $0.71$ {\scriptsize $[0.69, 0.74]$} & $0.68$ {\scriptsize $[0.64, 0.71]$} & $337$ & $0.63$ {\scriptsize $[0.57, 0.68]$} & $0.39$ {\scriptsize $[0.28, 0.49]$} & $364$ \\
 & SPADE & $0.67$ {\scriptsize $[0.63, 0.69]$} & $0.58$ {\scriptsize $[0.53, 0.62]$} & {\boldmath$221$} & $0.55$ {\scriptsize $[0.49, 0.61]$} & $0.31$ {\scriptsize $[0.19, 0.42]$} & {\boldmath$248$} \\
 & DUST & {\boldmath$0.75$} {\scriptsize $[0.72, 0.77]$} & {\boldmath$0.75$} {\scriptsize $[0.72, 0.77]$} & $328$ & {\boldmath$0.64$} {\scriptsize $[0.58, 0.69]$} & {\boldmath$0.51$} {\scriptsize $[0.41, 0.60]$} & $359$ \\
\bottomrule
\end{tabular*}

%% file: tables/appendix_data.tex
\begin{tabular}{llllrr}
\toprule
Organ & Dataset & & Probe & Files & Frames \\
\midrule[\heavyrulewidth]
Breast & BUS-BRA & \citep{data-busbra} & Linear & 1,875 & 1,875 \\
 & OASBUD & \citep{data-oasbud} & Linear & 99 & 198 \\
\addlinespace[2pt]
Carotid Artery & Ar-PlaqSegm1 & \citep{data-ar-plaqsegm1} & Linear & 540 & 540 \\
 & CUBS & \citep{data-cubs} & Linear & 500 & 500 \\
\addlinespace[2pt]
Cervix, Fetus & Fetal Planes & \citep{data-fetal-planes-zenodo} & Convex & 12,400 & 12,400 \\
\addlinespace[2pt]
Colon & C-TRUS & \citep{data-ctrus} & -- & 827 & 827 \\
\addlinespace[2pt]
Eye & ERDES & \citep{data-erdes} & Linear & 5,381 & 495,292 \\
\addlinespace[2pt]
Fetal Head & JNU-IFM & \citep{data-jnu-ifm} & Convex & 5,202 & 5,202 \\
 & PSFHS & \citep{data-psfhs} & Convex & 1,358 & 1,358 \\
\addlinespace[2pt]
Fetus & HC18 & \citep{data-hc18} & Convex & 999 & 999 \\
 & FOCUS & \citep{data-focus} & Convex & 300 & 300 \\
\addlinespace[2pt]
Gallbladder & UIdataGB & \citep{data-uidatagb} & Convex & 220 & 10,692 \\
\addlinespace[2pt]
Heart & MIMIC-IV-Echo & \citep{data-mimic-iv} & Phased & 3,339 & 150,180 \\
 & EchoNet TEE View & \citep{data-echonetteeview} & TEE & 520 & 55,261 \\
 & CAMUS & \citep{data-camus} & Phased & 3,000 & 21,232 \\
 & Unity & \citep{data-unity} & Phased & 7,522 & 7,522 \\
 & CACTUS & \citep{data-cactus} & Phased & 3,752 & 3,752 \\
\addlinespace[2pt]
Kidney & Kidney Stone & \citep{data-kidney-stone} & -- & 9,416 & 9,416 \\
 & Open Kidney & \citep{data-kidney-us} & Convex & 487 & 487 \\
\addlinespace[2pt]
Knee & Harvard Knee & \citep{data-harvard-knee} & Linear & 12,063 & 12,063 \\
\addlinespace[2pt]
Leg & ThrombUS+ & \citep{data-thrombus} & Linear & 2,341 & 337,703 \\
\addlinespace[2pt]
Liver & Liver Fibrosis & \citep{data-liver-histopathology} & Mixed & 6,323 & 6,323 \\
 & SMC-LUD & \citep{data-smc-lud} & -- & 1,013 & 5,385 \\
 & Annotated Liver & \citep{data-annotated-liver} & Convex & 735 & 735 \\
 & NAFLD Severity & \citep{data-nfld} & -- & 86 & 86 \\
\addlinespace[2pt]
Lung & POCUS COVID-19 & \citep{data-covid19-ultrasound} & Mixed & 166 & 20,172 \\
 & COVID-19 Simulated LUS & \citep{data-pulselab-covid19-sim} & Convex & 2,000 & 2,000 \\
 & LUS Classification v2 & \citep{data-katumba-lung-us} & Convex & 1,062 & 1,062 \\
 & LUS Classification v1 & \citep{data-katumba-lung-us} & Convex & 1,059 & 1,059 \\
 & LUS-BALD & \citep{data-lus-bald} & Mixed & 401 & 401 \\
\addlinespace[2pt]
Lymph node & LymphUs & \citep{data-lymph-us} & Linear & 338 & 338 \\
\addlinespace[2pt]
Nerve & Ultrasound Nerve & \citep{data-ultrasound-nerve} & Linear & 47 & 5,634 \\
\addlinespace[2pt]
Ovary & USOVA3D & \citep{data-usova3d} & Endocavitary & 35 & 7,429 \\
 & MMOTU & \citep{data-mmotu} & -- & 1,639 & 1,639 \\
\addlinespace[2pt]
Prostate & Micro-US Prostate & \citep{data-micro-prostate} & Transrectal & 75 & 2,910 \\
\addlinespace[2pt]
Thyroid & Stanford Thyroid & \citep{data-stanford-thyroid} & Linear & 192 & 17,412 \\
 & SegThy & \citep{data-seg-thyroid} & Linear & 32 & 15,820 \\
 & TN5000 & \citep{data-tn5000} & Linear & 5,000 & 5,000 \\
\midrule
\multicolumn{4}{l}{38 datasets, 19 organs} & 92,344 & 1,221,204 \\
\bottomrule
\end{tabular}

%% file: tables/appendix_test_data.tex
\begin{tabular}{llllrr}
\toprule
Organ & Dataset & & Probe & Files & Frames \\
\midrule[\heavyrulewidth]
Heart & EchoNet-LVH & \citep{data-echonet-lvh} & Phased & 12,000 & 1,957,928 \\
Breast & BUSI & \citep{data-busi} & Linear & 780 & 780 \\
Eye & Oculo & \citep{data-oculo} & -- & 1,630 & 1,630 \\
Liver & US-Liver & \citep{data-us-liver} & -- & 771 & 771 \\
Muscle & Radboud Muscle & \citep{data-muscle} & Linear & 1,363 & 1,363 \\
\bottomrule
\end{tabular}